\documentclass{iacrtrans}

\usepackage{comment}
\usepackage{orcidlink}

\usepackage{graphicx}
\usepackage{amsmath,amssymb}
\usepackage{apalike}
\usepackage{pdflscape}
\usepackage{booktabs}
\usepackage{array}
\usepackage{url}
\begin{document}

\title{FraudZero: Taxonomy-Guided Privacy-Preserving Aggregation for Cross-Institution Fraud Reporting}

\author{William J. Buchanan\inst{1}\orcidlink{0000-0003-0809-3523}, Jamie Gilchrist\inst{1}, Nanik Ramchandani\inst{1}
}

\institute{
Blockpass ID Lab, Edinburgh Napier University, Edinburgh, UK}


\maketitle

\begin{abstract}
Financial institutions hold detailed fraud records but face privacy and commercial constraints when sharing them. We present FraudZero, an application architecture that combines shared fraud-category definitions with verifiable distributed aggregation functions (VDAFs) for cross-institution statistical reporting. Institutions locally encode predefined fraud measurements and submit secret-shared inputs to independently operated aggregators; an authorised collector reconstructs only the aggregate result. The prototype uses Prio3 with three aggregators and supports bounded sums and Boolean counts. We evaluate workloads of 10--10,000 synthetic inputs and distinguish per-input cryptographic costs from the sequential-submission overhead of the benchmark harness. At 10,000 inputs, measured end-to-end throughput is 17.1 inputs/s for sum and 10.0 inputs/s for count under this sequential harness; these results are not estimates of concurrent production capacity. The contribution is a domain-specific reporting architecture and a distributed implementation study, not a new VDAF construction. We identify limitations concerning taxonomy consistency, small-cohort inference, reporting truthfulness, and the absence of realistic multi-category and concurrent-deployment experiments.
\end{abstract}

\section{Introduction}
Fraud reporting is fragmented across financial institutions. Fraud incident records may contain personally identifiable information (PII), details of financial losses, and commercially sensitive information about an institution's exposure to particular fraud types. Consequently, sector-level statistics often provide less detail than the underlying records. The National Crime Agency has highlighted the scale and underreporting of fraud in the United Kingdom \cite{nca}. A shared fraud classification alone does not resolve the confidentiality problem: institutions must also agree how statistics are calculated and who may learn the results.

This paper studies an application of verifiable distributed aggregation functions (VDAFs) \cite{davis2023vdaf,ietfVerifiableDistributed} to predefined, taxonomy-guided fraud measurements. The motivation is to calculate useful sector-level totals without handing each institution's plaintext input to a central analytics processor. We use the taxonomy proposed by Beals et al. \cite{beals2015framework} as a reference vocabulary. The prototype uses existing Prio3 primitives rather than proposing a new cryptographic protocol.

\paragraph{Contributions and scope.}
\begin{enumerate}
\item We specify a versioned cross-institution reporting model with canonical fraud attributes, formal semantic compatibility, a proposed task fingerprint and mappings to VDAF-compatible counts or bounded sums; institutions retain their original records.
\item We document an implemented distributed Prio3 workflow with separate clients, three aggregators (one leader and two helpers), and a collector, including the preparation and reconstruction steps.
\item We report reproducible workload definitions and measured component and end-to-end timings for 10--10,000 synthetic inputs; we distinguish actual measurements from a hypothetical parallelisation estimate.
\item We analyse the gap between cryptographic input privacy and institutional confidentiality, including small-cohort inference, collusion, dishonest reporting and selective participation.
\end{enumerate}

The scope of the implementation is deliberately limited. We measure one bounded loss sum and one category-specific Boolean count. Although taxonomy mapping motivates the design, multi-category distribution analysis, live taxonomy updates, concurrent production throughput, differential privacy and encrypted indicator matching are not experimentally validated in this study. We make this distinction explicit to avoid equating an illustrative application architecture with demonstrated functionality.

\section{Related Work}
\subsection{Fraud classification and shared semantics}
A cross-institution reporting system requires consistent definitions of what is being counted. Laleh and Abdollahi Azgomi classify fraud types and detection techniques \cite{laleh2009taxonomy}; Onwubiko proposes a morphology that characterises fraud by aspects including intent, channel and motivation \cite{onwubiko2020fraud}. Beals et al. provide a taxonomy for financial fraud, including hierarchical categories and contextual attributes \cite{beals2015framework}. These approaches help institutions assign common meanings to reporting labels but do not themselves conceal the underlying measurements.

For example, the category identifier \texttt{1.7.1} denotes romance scams in the taxonomy example in \cite{beals2015framework}. Associated attributes can include an Internet advertising channel or a particular payment method. Such tags should be treated as local classification inputs: they need not be disclosed in plaintext to aggregators if only a pre-agreed statistic is required. Classification quality and consistent interpretation remain governance questions rather than properties proved by Prio3.

\subsection{Fraud analysis versus private statistical reporting}
Bolton and Hand review statistical fraud detection methods \cite{bolton2002statistical}; Omair and Alturki describe fraud-detection indicators and business-process metrics \cite{omair2020taxonomy}. These works address detecting suspicious activity, whereas the present work addresses computing statistics over already classified incidents. FraudZero is not a fraud classifier or a fraud-detection model; it is a mechanism for aggregating predefined measurements.

\subsection{Private aggregation}
Prio established private, robust aggregate computation using secret-shared measurements and validity proofs \cite{corrigan2017prio}. VDAFs provide an interface for sharding, validating and aggregating inputs while preserving input privacy under stated trust assumptions \cite{davis2023vdaf,ietfVerifiableDistributed}. The Distributed Aggregation Protocol (DAP) describes how such functionality may be deployed across networked roles \cite{geoghegan2023distributed}. Existing Prio3 primitives include count, sum and histogram-like aggregations. This paper does not modify their cryptographic design; its contribution is to describe and measure their use in a distributed fraud-reporting setting.

\begin{table}[ht]
\centering\small
\caption{Separation of existing primitives from the application-level contribution.}
\label{tab:novelty}
\begin{tabular}{p{0.27\linewidth}p{0.31\linewidth}p{0.32\linewidth}}
\toprule
Component & Existing foundation & FraudZero role or current evidence \\
\midrule
Input sharing and validity & Prio3/VDAF \cite{ietfVerifiableDistributed} & Existing primitives used by the Go prototype \\
Independent aggregators & DAP/VDAF roles \cite{geoghegan2023distributed} & Three-aggregator distributed implementation \\
Fraud measurement definitions & Fraud taxonomy \cite{beals2015framework} & Versioned semantics and task-fingerprint compatibility specified; not implemented; two primitives benchmarked \\
Institutional output controls & Governance / statistical disclosure controls & Requirements identified; not implemented or experimentally validated \\
Multi-category dynamic reporting & Application extension & Proposed; not benchmarked in this work \\
\bottomrule
\end{tabular}
\end{table}

\section{FraudZero System and Aggregation Method}
\subsection{Design objective and trust domains}
FraudZero separates the party that holds an incident record from the parties that compute an aggregate. A \emph{client} runs within a participating institution and maps its local data to an agreed measurement. Each of three \emph{aggregators} receives only the report share addressed to it. An authorised \emph{collector} receives aggregate shares and reconstructs the task result. Aggregators should operate in independent trust domains. Protecting communication and coordinating tasks across institutions remain deployment responsibilities; the VDAF protocol does not automatically solve them.

\begin{figure}[ht]
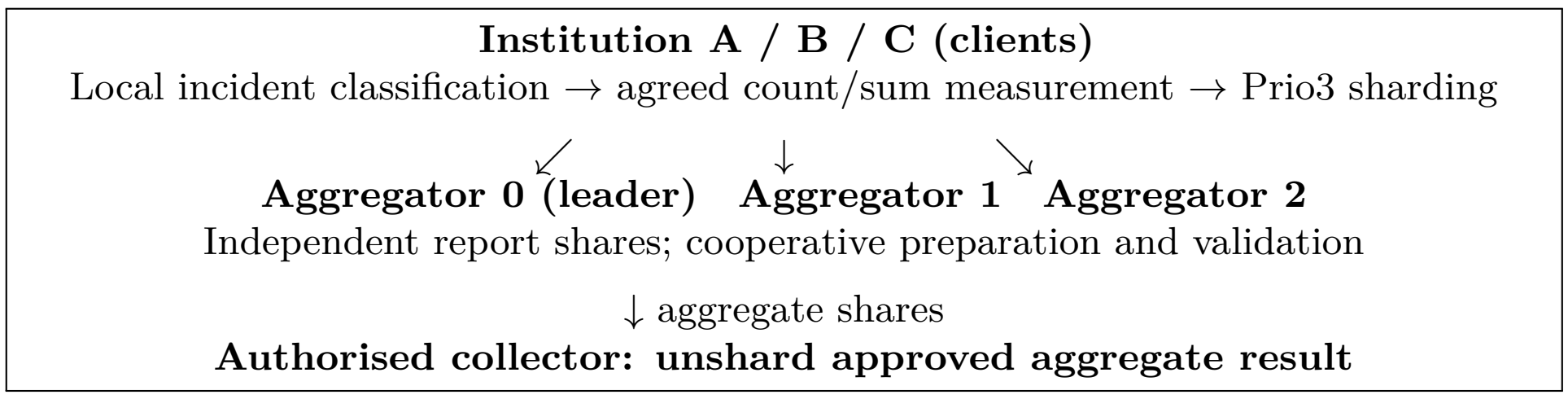

\centering
\fbox{\begin{minipage}{0.91\linewidth}
\centering\small
\textbf{Institution A / B / C (clients)}\\
Local incident classification $\rightarrow$ agreed count/sum measurement $\rightarrow$ Prio3 sharding\\[0.5em]
$\swarrow$\hspace{5em}$\downarrow$\hspace{5em}$\searrow$\\[-0.2em]
\textbf{Aggregator 0 (leader)}\quad \textbf{Aggregator 1}\quad \textbf{Aggregator 2}\\
Independent report shares; cooperative preparation and validation\\[0.5em]
$\downarrow$ aggregate shares\\
\textbf{Authorised collector: unshard approved aggregate result}
\end{minipage}}
\caption{Implemented cryptographic workflow. Other analytic services (for example, encrypted indicator lookup or homomorphic search) are outside the evaluated system.}
\label{fig:workflow}
\end{figure}

\subsection{Taxonomy model and canonical incident representation}
\label{sec:taxonomy-model}
FraudZero adopts the fraud taxonomy of Beals et al. \cite{beals2015framework} as a reference vocabulary rather than proposing a new classification system. The taxonomy supplies a hierarchical fraud-type identifier and contextual descriptors. For example, \texttt{1.7.1} identifies romance scams in the reference taxonomy; channel and payment-method tags provide additional characteristics of an incident. The use of a common vocabulary is necessary, but insufficient: organisations must also agree on the reporting semantics associated with each category and attribute.

For reporting purposes, we distinguish a \emph{fraud case}, which may involve several transactions, from an \emph{incident measurement}, the unit counted under a particular task. A local normalised record can be represented as
\begin{equation}
 r=(\rho,t,c,\mathbf{a},\ell,u,q),
 \label{eq:incident-record}
\end{equation}
where $\rho$ is a locally held case or event identifier, $t$ is its reporting timestamp, $c$ is its primary taxonomy category, $\mathbf{a}$ is a vector of optional contextual attributes, $\ell$ is the reportable loss, $u$ denotes its monetary unit or currency, and $q$ records local classification status or quality. Identifiers and the underlying record are retained within the institution; this tuple describes a \emph{proposed canonical mapping}, not a wire format implemented or validated in the present prototype.

A hierarchical category may have ancestors and descendants. A reporting task must specify whether membership means \emph{exactly} category $c$ or any descendant of $c$. For a single mutually exclusive primary category, these rules avoid double-counting across sibling categories. If incidents may have multiple labels, an institution must either apply an agreed precedence rule or report separate non-exclusive attribute counts; the sum of such counts need not equal the number of unique incidents. Unknown, disputed and unclassified cases should use explicit reserved categories rather than being silently omitted.

\subsection{Shared reporting task and semantic compatibility}
\label{sec:taxonomy-task}
A reporting task is defined before any Prio3 input is generated. We propose a versioned task descriptor:
\begin{equation}
 \tau=(v,e,m,c,p,f,u,s,B,R),
 \label{eq:task-descriptor}
\end{equation}
where $v$ is the taxonomy and mapping version; $e$ is the reporting epoch; $m$ specifies the metric and aggregation primitive; $c$ identifies the category of interest; $p$ specifies exact or descendant-inclusive matching; $f$ contains any \emph{pre-agreed} inclusion criteria; $u$ denotes the reporting currency or unit; $s$ is the integer scaling and rounding convention; $B$ is the permitted input bound; and $R$ identifies the authorised output recipient and release policy. In deployment, the task descriptor would also bind a task identifier, cryptographic parameters and verification-key configuration. This is a design specification; automated task negotiation and taxonomy-version management have not been evaluated.

\paragraph{Normative semantics of a reporting task.}
A task descriptor is meaningful only together with a deterministic interpretation of its fields. Let $\mathcal{T}_v$ denote the immutable taxonomy release identified by $v$, including category identifiers, their parent--child relationships and any reserved values. Let $\mathcal{M}_v$ denote the corresponding versioned mapping rules. For a record $r$, define
\begin{equation}
 F_{\tau}(r)=\bigl(P_{\tau}(r),L_{\tau}(r)\bigr),
 \label{eq:semantic-function}
\end{equation}
where $P_{\tau}$ is the eligibility/category predicate and $L_{\tau}$ is the integer-valued amount obtained using the agreed unit, currency conversion, scaling and rounding rules. The descriptor also fixes the reporting unit (case, incident or transaction), the date field used for epoch assignment, inclusion of disputed and missing records, category precedence, deduplication rules, and whether an ancestor category includes descendants. These conventions must be versioned with the mapping rules rather than left to each institution's discretion. In particular, gross and net losses, transaction and detection dates, and exclusive and overlapping category counts are distinct tasks even if their human-readable labels coincide.

\paragraph{Canonical task identity.}
We propose a canonical, unambiguous serialisation $\operatorname{Can}(\tau,\mathcal{T}_v,\mathcal{M}_v,\pi)$, where $\pi$ contains the VDAF variant, aggregator count, numeric domain, verification-key identifier and protocol parameters. A suitable implementation must fix field order, data types, character encoding, treatment of optional fields, and integer and timestamp representation, and must reject unknown or ambiguous values. Define the task fingerprint
\begin{equation}
 h_{\tau}=H\!\left(\texttt{FraudZero-task-v1}\,\|\,\operatorname{Can}(\tau,\mathcal{T}_v,\mathcal{M}_v,\pi)\right),
 \label{eq:task-fingerprint}
\end{equation}
where $H$ is a collision-resistant hash and $\|$ denotes unambiguous concatenation. The domain-separation string distinguishes task fingerprints from other hashes. The fingerprint identifies the agreed specification; it is not a privacy proof, signature, or guarantee that an institution applied the specification correctly. A separate authenticated configuration-distribution mechanism would be necessary to prevent substitution of a malicious task descriptor.

\paragraph{Compatibility condition.}
For institutions $i,j$ participating in the same aggregation task, write $\tau_i\equiv_{\mathrm{sem}}\tau_j$ if they use the same taxonomy and mapping versions, reporting granularity, epoch, classification and financial semantics, aggregation and input bounds, and authorised release policy. A sufficient operational admission rule for a proposed deployment is
\begin{equation}
 \operatorname{Accept}(i,\tau)\Longrightarrow
 h_{\tau_i}=h_{\tau}^{*}\ \land\
 \operatorname{ConfigOK}(\pi_i,\pi^{*}),
 \label{eq:task-compatibility}
\end{equation}
where $h_{\tau}^{*}$ and $\pi^{*}$ are the authenticated task fingerprint and protocol configuration agreed for the aggregation epoch. If canonicalisation is injective over permitted task definitions and the hash is collision-resistant, matching fingerprints give strong evidence that the \emph{declared} task specifications agree. This does not imply that the locally held records are correct or that a participant computed $F_{\tau}$ faithfully. Conversely, a mismatch must lead to separate tasks or rejection, never silent co-aggregation.

\paragraph{Correctness invariant and enforcement boundary.}
Let $M_{i,\tau}$ be the submitted measurement derived locally from institution $i$'s records under the task's specified granularity, and $\mathcal{I}_{\tau}$ the accepted reporting participants or reports. The intended semantic correctness condition is
\begin{equation}
 A_{\tau}=\sum_{i\in\mathcal{I}_{\tau}} M_{i,\tau}
 =\sum_{i\in\mathcal{I}_{\tau}}\operatorname{Map}_{\tau}(D_i(e)),
 \label{eq:semantic-invariant}
\end{equation}
with the inner mapping understood as one submitted value per task (or a sum of separate incident-level measurements). The equality on the right is an \emph{application-level requirement}: Prio3 can check that encoded values satisfy its configured algebraic constraints, but cannot check that local records were complete, deduplicated, accurately classified or processed according to $\operatorname{Map}_{\tau}$. Task fingerprints similarly ensure agreement on declared semantics, not correctness of private source data. Record-level audit and institutional controls remain required.

\paragraph{Example of semantic mismatch.}
If institution A reports losses by the incident date and institution B uses the detection date, both may submit individually valid bounded-sum inputs, but the resulting epoch total has no agreed meaning. The date-selection field must therefore differ in their canonical task descriptors; the fingerprints must not match and the reports must not be aggregated together. The same applies if one institution reports pounds and another pence, or if one counts cases and another counts transactions. This compatibility and rejection mechanism is a \emph{proposed specification}, not an implemented or experimentally verified feature of the current prototype.

\begin{table}[ht]
\centering\small
\caption{Illustrative task semantics for taxonomy-guided reporting; these are proposed definitions, not additional benchmarked metrics.}
\label{tab:taxonomy-tasks}
\begin{tabular}{p{0.22\linewidth}p{0.32\linewidth}p{0.35\linewidth}}
\toprule
Metric & Local mapping & Aggregation requirement \\
\midrule
Incident count & One qualifying Boolean per incident & Prio3 Boolean count, or bounded sum of local counts \\
Loss by category & Non-negative integer-scaled loss for qualifying records & Bounded sum with specified units and bounds \\
Category distribution & Counts for agreed disjoint categories & Separate tasks or a suitable histogram/vector VDAF (not benchmarked) \\
\bottomrule
\end{tabular}
\end{table}

\subsection{Taxonomy-to-VDAF measurement mapping}
\label{sec:taxonomy-mapping}
Let $D_i(e)$ denote institution $i$'s locally retained records in epoch $e$, and let $P_{\tau}(r)\in\{0,1\}$ be the deterministic predicate specified by $\tau$. For an \emph{incident-level} Boolean count, a qualifying record gives
\begin{equation}
 b_{i,r,\tau}=P_{\tau}(r)\in\{0,1\}, \qquad
 C_{\tau}=\sum_i\sum_{r\in D_i(e)}b_{i,r,\tau}.
 \label{eq:incident-count}
\end{equation}
One Boolean measurement per record is compatible with a Boolean count task. Alternatively, if an institution first constructs a local count,
\begin{equation}
 n_{i,\tau}=\sum_{r\in D_i(e)}P_{\tau}(r), \qquad
 C_{\tau}=\sum_i n_{i,\tau},
 \label{eq:institution-count}
\end{equation}
then $n_{i,\tau}$ is generally \emph{not} Boolean: it requires an appropriately bounded integer-sum VDAF, not the Boolean-count primitive. The two approaches have different report granularity and privacy implications. The evaluated prototype accepts one CSV-derived measurement per metric and does not establish an end-to-end institution-level preprocessing pipeline.

For financial losses, let $L_{\tau}(r)$ convert the agreed reportable amount into a non-negative integer using the task's currency, scaling and rounding rules. The locally accumulated loss is
\begin{equation}
 z_{i,\tau}=\sum_{r\in D_i(e)}P_{\tau}(r)L_{\tau}(r), \qquad
 Z_{\tau}=\sum_i z_{i,\tau}.
 \label{eq:institution-loss}
\end{equation}
The corresponding VDAF input must satisfy the selected bounded-sum parameters. Bounds must be checked against the \emph{submitted measurement} (individual loss or institution-level total, depending on the task), and the aggregate range must remain unambiguous in the chosen finite-field representation. Negative adjustments, refunds and recovery values need separately defined encoding or reporting tasks; they cannot silently be introduced into a non-negative bounded sum.

For a proposed multi-category extension with an agreed, disjoint category set $\mathcal{C}$, an institution could define $\mathbf{n}_{i}=(n_{i,c})_{c\in\mathcal{C}}$ and compute $\mathbf{N}=\sum_i\mathbf{n}_i$. Such a vector requires an explicitly selected suitable VDAF construction or multiple separately configured tasks. The current experiments do not benchmark vector, histogram or dynamically revised taxonomy tasks.

\subsection{Illustrative cross-institution aggregation}
\label{sec:taxonomy-example}
Consider three hypothetical institutions reporting counts and integer-valued losses for a single agreed category and epoch. Suppose their local count measurements are 12, 7 and 5, and their corresponding loss totals are 1200, 500 and 800 units. The authorised global results would be $C_{\tau}=24$ incidents and $Z_{\tau}=2500$ units. These are \emph{illustrative arithmetic values, not experimental results}. In a proposed institution-level implementation, each count and loss total would be submitted under a separate, appropriately bounded sum task; independent aggregators would process shares and the collector would reconstruct only the authorised totals. The protocol protects submitted measurements from a single aggregator under the stated trust assumptions; it does not prevent deduction from small published cohorts.

A minimal semantic validation exercise should additionally vary categories, incident multiplicity, overlapping attributes, missing values, loss amounts, reporting epochs and taxonomy versions, checking reconstructed results against a plaintext oracle on synthetic records. That experiment has \emph{not} been performed in the evaluation reported here.

\subsection{Governance, disclosure and current scope}
\label{sec:taxonomy-governance}
The taxonomy mapping is deterministic only after the participating institutions have agreed its semantics. A valid Prio3 proof establishes that an encoded input satisfies mathematical constraints, not that the underlying fraud incident occurred, that the chosen category is correct, or that all eligible records were included. Institutional policies, audit trails and independent classification review remain necessary. Moreover, agreed categories do not remove output-disclosure risks: small cohorts and overlapping category or time-window releases may reveal sensitive institutional statistics. The proposed task descriptor therefore includes an output release policy, but task-fingerprint admission, minimum-cohort enforcement, query-overlap controls and differential privacy are \emph{not implemented} in the present prototype.

The measured implementation supports a Prio3 bounded sum and Boolean count, evaluated separately and sequentially on synthetic CSV-derived measurements. Canonical serialisation, authenticated task agreement and rejection on fingerprint mismatch remain proposed safeguards rather than implemented mechanisms. The taxonomy model above is a concrete specification of how these primitives \emph{could} be applied consistently across organisations; it does not assert that taxonomy-wide interoperability, automated version negotiation or the illustrative institution-level pipeline has been implemented or experimentally validated.

\subsection{Distributed Prio3 workflow}
The prototype implements the standard VDAF stages \cite{ietfVerifiableDistributed}: (1) client sharding into a public share and one input share per aggregator; (2) cooperative preparation, including validity checking; (3) local accumulation of accepted output shares; and (4) collector unsharding of the final aggregate shares.

The client sends report shares directly to the three aggregator endpoints. Each aggregator performs \texttt{PrepInit}; helpers supply preparation shares to the leader, which orchestrates the preparation exchange using CIRCL's \texttt{PrepSharesToPrep}; aggregators complete the round using \texttt{PrepNext}. The leader's coordination role does not imply it alone guarantees integrity: the security argument relies on the stated Prio3 assumptions and the independent checks of at least one honest aggregator. Operational issues such as replay prevention, task agreement, transport confidentiality and failure recovery need explicit deployment controls.

\subsection{Meaning and limits of validity proofs}
Prio3's fully linear proof (FLP) mechanism verifies prescribed mathematical constraints on encoded inputs without revealing those inputs under the protocol's trust assumptions \cite{davis2023vdaf}. Examples include Boolean constraints or bounds on integer measurements. FLP validation does \emph{not} prove that a reported incident happened, that its taxonomy label was correctly assigned, that an institution included all incidents or that a submitted financial loss reflects the institution's books. Those properties require source-data controls, audits and governance.

\section{Evaluation}

We evaluate the performance of our Prio3-based VDAF system, with three aggregators (one leader and two helpers) and a collector, at scales ranging from 10 to 10,000 client inputs for both sum and count operations. The objective is to characterise the per-report cryptographic costs relevant to real distributed deployments. However, the benchmark harness inflates end-to-end wall-clock times because client metrics are generated and submitted sequentially. This design avoids provisioning as many concurrent client instances as there are inputs (10, 100, 1,000 or 10,000). Consequently, aggregate client preparation times are not representative of a concurrent production deployment. 

\subsection{Deployment Setup}

\textbf{Deployment and roles.} The \emph{client} is a standalone Go binary that implements the client role. It reads a local data measurement (e.g., from a CSV file), encodes it for the selected VDAF metric, performs Prio3 \emph{sharding} locally (producing a VDAF \emph{public share} and one encrypted VDAF \emph{input share} per aggregator), and uploads one \emph{report} per epoch. 

In DAP terminology, a report contains report metadata, a VDAF public share, and one encrypted VDAF input share for each aggregator; each aggregator receives a corresponding \emph{report share}. In our implementation, the client submits report shares \emph{directly to each aggregator} (one HTTP POST request per aggregator); the leader never forwards input shares.

After receiving its report share, each aggregator participates in the Prio3 \emph{preparation} protocol. Specifically, each aggregator runs the initial preparation step (\emph{PrepInit}) to produce a preparation state and a first-round preparation share. The helpers forward their first-round preparation shares to the leader. The leader \emph{orchestrates} preparation by collecting these shares from all aggregators and running the Prio3 combination step to derive the next preparation message (\texttt{PrepSharesToPrep} in CIRCL, where the FLP decision logic is finalised). The leader then distributes this message to all aggregators, including itself, and each completes preparation locally (e.g., using \emph{PrepNext}) to produce output shares. 

However, this orchestration pattern does \emph{not} make the leader a unilateral verifier. Each aggregator performs its own local preparation steps and rejects an inconsistent preparation message. Under the standard DAP/Prio3 trust model, integrity guarantees rely on at least one honest aggregator enforcing these checks (e.g., refusing to proceed or store outputs following a failure). 

The collector subsequently fetches aggregate shares from the aggregators and reconstructs the final aggregate.

\subsubsection{Client design and data flow}
The client binary is configured using command-line flags (aggregator URLs, CSV path, selected metric, aggregation operation (e.g., \texttt{sum} or \texttt{count}), and optional filters).  It reads CSV data, extracts the chosen column(s), encodes the measurement(s), runs Prio3 sharding locally (including the proof material required by Prio3), and uploads the resulting report shares to the aggregators (the same public share, plus an aggregator-specific share indexed 0, 1 or 2). Data therefore enters the system as CSV input and CLI parameters; the client performs measurement encoding
and VDAF share generation before any network submission. In production, the same
client implementation could be driven by a different front-end (e.g., an API or
scheduled batch job) rather than the benchmark harness.

\subsubsection{Relevant performance metrics for real-world deployment}

In a real deployment involving many clients, the clients are distributed and submit reports concurrently. Therefore, the wall-to-wall times in our benchmarks, which include the initial submission phase (preparing client shares in batches rather than concurrently), are not representative of production performance. Consequently, we treat benchmark wall-to-wall times, including sequential client submission, as a property of the test harness (which supports large $N$ without provisioning $N$ concurrent client machines). We focus instead on per-report costs that are relevant under real concurrency. 

The metrics relevant to real deployments are:
(1) per-client \emph{sharding and submission} cost (encoding, proof generation,
secret-sharing, and uploading one report share to each Aggregator);
(2) Aggregator-side per-report costs during VDAF \emph{preparation}
(\emph{PrepInit/PrepNext}), including the Leader’s combination step that derives the
preparation message (CIRCL \texttt{PrepSharesToPrep}, where FLP decision logic is finalised); and
(3) Collector fetch and reconstruction cost per collection. These determine system capacity when many clients submit independently.

\textbf{Report and input terminology.} In Table~\ref{table:component_performance},
we use \emph{per-input} to mean: \emph{one client measurement for one metric}, i.e., one VDAF input that produces one input share per aggregator for that metric. In DAP terms, this corresponds to a \emph{report} for that metric, which is then split into one \emph{report share} per Aggregator (each holding that Aggregator's encrypted input share plus the same public share).

\textbf{Workload and scales.} We benchmark four scales ($N \in \{10, 100, 1000, 10000\}$), with three runs per scale. Each run executes (i) single-metric sum and (ii) single-metric \texttt{count}. We also evaluate a two-metric workload in which these metrics are executed back-to-back to exercise the system under repeated report submission and to validate additive scaling across metrics.

\textbf{Metric submission granularity and batching.}

In typical VDAF deployments, a \emph{report} encodes one client measurement for one task or metric. Therefore, submitting one metric per HTTP request is not inherently unrealistic. In a production system, clients may need to contribute to many metrics (i.e., all or a subset of the Stanford Fraud Taxonomy labels). These contributions can be submitted sequentially (simplifying load management), in parallel (reducing latency, potentially using queues and workers), or in bounded batches (e.g., four batches of 25 metrics), with server-side parallelism to reduce per-request overhead while controlling payload size and memory use. Our one- and two-metric benchmarks therefore primarily characterise the \emph{per-metric} costs that accumulate under batching and provide a basis for projecting performance to larger metric sets using an additive cost model. 

\textbf{Metrics.} We evaluate two fraud-relevant aggregations:
\begin{itemize}
  \item \textbf{Sum}: Prio3 sum over \texttt{LossAmount} with a bound of 200 million.
  \item \textbf{Count}: Prio3 \texttt{count\_if} over \texttt{FraudCategoryLabel}
  for which the label equals ``Romance Scam''.
\end{itemize}
Each client contributes one measurement per metric. In our synthetic workload, the
expected results are: sum $= 250 \times N$ and count $= N$.

\textbf{Timing sources and naming conventions.} Component timings are taken from the
Leader’s reported averages in the canonical JSON outputs:
\texttt{prep\_init\_avg\_us} (Create), \texttt{combine\_avg\_us} (Combine),
\texttt{flp\_verify\_avg\_us} (FLP Verify). Collector fetch time is reported as
\texttt{fetch\_avg\_ms}. Note that Create/Combine/FLP Verify are \textbf{per-input}
microsecond costs, whereas Collector fetch is a \textbf{per-collection} millisecond
cost (fetching all aggregate shares for the run at scale $N$).

We align these labels to the protocol as follows:
(i) \textbf{Create} corresponds to the per-input preparation initialisation step
(\emph{PrepInit}) performed by an Aggregator for each report share; \cite{ietfVerifiableDistributed}
(ii) \textbf{FLP Verify} corresponds to the validity-checking work finalised when
deriving the preparation message in Prio3 (i.e., FLP decision logic as implemented
in CIRCL’s \texttt{PrepSharesToPrep}); \cite{ietfVerifiableDistributed}
and (iii) \textbf{Combine} is the benchmark’s label for Leader-side per-input
combination/orchestration work while deriving the preparation message for this
implementation. Because ``Combine'' is a benchmark label (not a normative VDAF
function name), we treat it as an implementation-specific timing category rather
than a protocol term.

\subsection{Experimental scope and reporting limitations}
The benchmark uses synthetic measurements rather than a realistic multi-category institutional fraud dataset. The sum task has a fixed per-input loss of 250, and every input matches the ``Romance Scam'' predicate for the count task. Consequently, the expected outputs $250N$ and $N$ confirm arithmetic aggregation for these simple cases; they do not validate classification accuracy, heterogeneous fraud distribution, taxonomy-version interoperability or meaningful emerging-pattern detection. A genuine multi-bank study with differently distributed incident categories, missing values and non-uniform losses remains necessary.

The number $N$ is the number of submitted \emph{client measurements} for a metric, not necessarily the number of separately operated financial institutions. The benchmark does not establish achievable real-world cross-bank participation, latency under concurrent submission or fault tolerance. No unreported experimental values are inferred from the estimates below.

\subsection{Component-Level Performance}

Table~\ref{table:component_performance} summarises component-level costs for the Leader and Collector. Here, ``input'' refers to one client measurement for one metric. Create/Combine/FLP Verify are per-input cryptographic costs in microseconds. Collector fetch (Aggr) is the time to fetch all aggregate shares for the batch at scale $N$ (per run), and therefore grows with $N$.

We report the three runs (R1, R2 and R3) and their average (Avg) to show run-to-run variation. On occasion, a run at a smaller scale (e.g.\ 100) can be slower than a run at a larger scale (e.g.\ 1,000) due to scheduling and timer resolution. Zeros at small scales (e.g.\ Create or FLP Verify at $N=10$) occur when the measured time is below timer resolution and do not indicate that the operation was skipped.

For $N \ge 100$, Create is stable: sum Create averages $\approx 72$--$93~\mu$s per input and count Create averages $\approx 6$--$15~\mu$s per input, consistent with $O(1)$ per-input preparation. Combine is similarly stable at $\approx 48$--$65~\mu$s (sum) and $\approx 58$--$63~\mu$s (count) for larger scales. FLP verification becomes consistently measurable for $N \ge 1000$ at $\approx 1$--$3~\mu$s per input, and may appear as $0~\mu$s at small scales when falling below timer resolution. Collector fetch increases with scale and remains below $0.5$ seconds at $N=10000$, matching the linear growth in fetched bytes.

\subsection{Sequential Multi-Metric Performance and Unmeasured Parallelisation Estimate}
\label{subsec:multimetric_perf}
Many fraud analytics workloads require multiple aggregations over the same cohort. Our benchmark includes a two-metric test, which executes the metrics back-to-back (sum followed by \texttt{count\_if}) and records the wrapper wall time for the combined run. This workload aims (i) to validate whether costs are approximately additive across metrics in our implementation and (ii) to provide a baseline for projections to larger metric sets under batching. 

In a production deployment, multiple metrics can be parallelised across cores and/or aggregator workers. To provide an estimate, we calculate an unmeasured idealised two-core parallel wall time approximation as the maximum of the corresponding single-metric wall times (i.e., parallel time $\approx \max(T_{\text{sum}}, T_{\text{count}})$). When a deployment batches a larger taxonomy, the same principle applies: wall time is bounded below by the slowest batch/worker under the chosen parallelism strategy.

Table~\ref{table:multimetric_perf} reports the two-metric wrapper wall time
(\texttt{total\_wall\_to\_wall\_s}) and the estimated two-core parallel time. Across all scales, the sequential run is close to $2\times$ the parallel estimate, yielding an hypothetical speedup of $\approx 1.7$--$1.8\times$.

\begin{table*}
\begin{center}
\begin{tabular}{ l r r r r r r }
\hline
\textbf{Scale} & \textbf{Seq R1 (s)} & \textbf{Seq R2 (s)} & \textbf{Seq R3 (s)} &
\textbf{Seq Avg (s)} & \textbf{Est. parallel (s)} & \textbf{Speedup} \\
\hline
10     & 1.27  & 1.01  & 0.98  & 1.09  & 0.61  & 1.8$\times$ \\
100    & 10.07 & 9.38  & 9.46  & 9.63  & 5.41  & 1.8$\times$ \\
1,000  & 96.28 & 93.85 & 86.21 & 92.12 & 54.77 & 1.7$\times$ \\
10,000 & 902.65 & 920.72 & 920.02 & 914.47 & 515.58 & 1.8$\times$ \\
\hline
\end{tabular}
\caption{Two-metric workload timing and parallelisation estimate (metrics: sum and
\texttt{count\_if}). Seq is the measured wrapper wall time for executing both metrics
back-to-back. Est. parallel is a two-core estimate computed as the maximum of the
single-metric wall times (averaged over runs). Speedup = Seq Avg / Est. parallel.}
\label{table:multimetric_perf}
\end{center}
\end{table*}

\subsection{Wall-to-Wall System Performance}

Table~\ref{table:wall_to_wall} presents end-to-end system performance, including network and process overhead in the distributed deployment. The rate measures \emph{system-level} throughput (inputs completing the full pipeline per second), rather than throughput per aggregator or client. As discussed above, sequential client submission dominates this benchmark. 

\textbf{Processing time} is negligible at smaller scales ($<0.1$~s for 10--1,000 inputs) but increases at 10,000 inputs (31.76--31.80~s, approximately 3--5\% of the total), including aggregator coordination overhead. \textbf{Collection time} remains below 1~s at every scale for both operations. Regarding \textbf{throughput}, the system achieves approximately 10--23 inputs/s across the tested scales. Sum operations achieve 16.4--22.6 inputs/s, compared with 10.0--20.7 inputs/s for count operations. At intermediate scales (100--1,000 inputs), both operations achieve approximately 20--21 inputs/s.

\begin{table*}
\begin{center}
\begin{tabular}{ l r r r r r r }
\hline
\textbf{Op} & \textbf{Scale} & \textbf{Total (s)} & \textbf{Sub (s)} & \textbf{Proc (s)} & \textbf{Coll (s)} & \textbf{Rate} \\
\hline
Sum & 10 & 0.61 & 0.52 & 0.00 & 0.08 & 16.4 \\
Sum & 100 & 4.92 & 4.84 & 0.00 & 0.07 & 20.3 \\
Sum & 1,000 & 44.34 & 44.25 & 0.02 & 0.07 & 22.6 \\
Sum & 10,000 & 583.51 & 551.28 & 31.76 & 0.47 & 17.1 \\
\hline
Count & 10 & 0.89 & 0.50 & 0.02 & 0.37 & 11.2 \\
Count & 100 & 4.99 & 4.63 & 0.00 & 0.36 & 20.0 \\
Count & 1,000 & 48.28 & 47.90 & 0.00 & 0.38 & 20.7 \\
Count & 10,000 & 998.65 & 966.43 & 31.80 & 0.42 & 10.0 \\
\hline
\end{tabular}
\caption{Wall-to-wall timing for distributed VDAF system. Op = operation 
type, Scale = number of client inputs, Total = end-to-end time from test 
start to final result, Sub = submission phase (client-side processing and 
HTTP requests), Proc = processing phase (aggregator coordination and share 
processing), Coll = collection phase (collector fetch, aggregate, unshard), 
Rate = throughput in inputs/second.}
\label{table:wall_to_wall}
\end{center}
\end{table*}

\section{Security Analysis and Limitations}
\subsection{Adversary model and trust assumptions}
We consider an adversary who can observe network traffic, compromise a subset of aggregators, submit malformed measurements through an authorised client, or combine published outputs with outside knowledge. The confidentiality of individual Prio3 measurements requires that at least one aggregator holding a required input share remain honest and non-colluding \cite{davis2023vdaf,ietfVerifiableDistributed}. We do not assume the collector is inherently trustworthy or that participants report completely and truthfully. End-to-end operational security additionally requires encrypted authenticated communications, shared task configuration, controlled access to outputs and appropriate deletion of sensitive shares.

\subsection{Cryptographic input privacy versus institutional confidentiality}
No individual aggregator should recover a measurement from its own share under the protocol's privacy assumptions. This is \emph{input privacy}, not a guarantee that a published sum or count conceals each institution's contribution. For two institutions A and B, if A sees $X_{\mathrm{total}}$ and knows its own $X_A$, then
\begin{equation}
X_B=X_{\mathrm{total}}-X_A.
\label{eq:inference}
\end{equation}
Thus, a valid aggregate can disclose B's exact contribution even without any aggregator compromise. Sparse categories, repeated queries, overlapping epochs and narrow attribute slices can create related inference channels. A deployment should define minimum participation thresholds, suppress or combine small buckets, restrict overlapping queries and authorise access on a need-to-know basis. Differential privacy may offer additional protection, subject to a carefully defined privacy budget and a utility assessment; neither it nor the other disclosure controls is implemented or evaluated in this prototype.

\subsection{Validity does not establish truthfulness}
VDAF preparation can reject invalidly encoded measurements under the protocol's assumptions. It cannot determine whether an institution deliberately mislabels incidents, omits losses, reports the same incident twice or submits misleading but valid data. Client authentication, report identifiers and replay controls can help control unauthorised or duplicated submissions, but cross-institution deduplication and source-level auditing remain unresolved. Accurate sector-level statistics also depend on consistent participation and shared classification definitions.

\subsection{Compromise, collusion and availability}
Colluding aggregators that collectively obtain all input shares could reconstruct private measurements. Long-term retention raises the risk of successive compromises revealing previously submitted shares; deployments should minimise retention and protect aggregator keys. Failure or withdrawal of an aggregator can prevent completion of a task unless suitable recovery procedures exist. Selective withdrawal by an institution can bias the apparent fraud trend even when all submitted values satisfy their validity proofs. The present experiments do not test malicious aggregator behaviour, network partition, replay attacks, dropout recovery or repeated-query inference.

\subsection{Operational mitigations}
Production use should incorporate mutually authenticated transport (for example TLS), per-aggregator input-share encryption where required by the selected DAP workflow, independent aggregator administration, task and epoch configuration controls, authorised collector access, verifiable report identifiers, retention limits and incident-response procedures. Protecting the VDAF verification key and keeping task parameters consistent across institutions are essential. These measures are requirements for deployment, not claims that a complete regulatory-grade control framework has been validated in this study.

\section{Discussion and Threats to Validity}
\paragraph{Construct validity.} The benchmark tests a fixed-value sum and a predicate matched by all reports. These measurements do not capture classification ambiguity, sparse categories, overlapping attributes, false reports or shifts in fraud prevalence.

\paragraph{External validity.} Synthetic inputs, a single-metric submission model and sequential report generation do not reproduce a production banking environment with geographically distributed operators, independent security domains and variable network conditions.

\paragraph{Performance interpretation.} The Table~\ref{table:component_performance} microsecond figures measure selected implementation phases. They must not be treated as total per-report client costs or system throughput. Table~\ref{table:multimetric_perf} provides an estimated parallel time based on single-metric runs, not a parallel experiment. Substantial submission overhead in the measured wall times prevents extrapolation of concurrent throughput without further tests.

\paragraph{Privacy interpretation.} Cryptographic concealment of individual report shares does not prevent output differencing, false reporting, selective participation or collusion outside the protocol's assumptions. Neither an institutional minimum-cohort threshold nor a formal output privacy budget has been enforced in the evaluated prototype.

\section{Conclusions}
FraudZero demonstrates an application of existing Prio3 verifiable distributed aggregation to a cross-institution fraud-reporting workflow. Its prototype separates local measurement creation, cooperative validation by three aggregators and reconstruction by a collector. In synthetic tests of up to 10,000 measurements, the component timings show relatively small cryptographic processing costs, while overall timing is dominated by sequential submission. This supports the feasibility of the basic count and bounded-sum implementation but does not establish concurrent production scalability or realistic taxonomy-wide fraud analytics.

The principal research contribution is the specified taxonomy-to-measurement reporting model and its distributed systems instantiation, not a new cryptographic primitive. Secure deployment further depends on consistent classification rules, independent aggregation trust domains, truthful reporting and carefully controlled publication of aggregates. Multi-category experiments and measured concurrent deployment are needed before stronger claims can be made about sector-wide fraud intelligence.

\bibliographystyle{apalike}
\bibliography{main}

\begin{landscape}

\begin{table}[p]
\centering
\small
\setlength{\tabcolsep}{5pt}

\resizebox{\linewidth}{!}{%
\begin{tabular}{l*{16}{r}}
\hline
& \multicolumn{4}{c}{\textbf{Scale 10}}
& \multicolumn{4}{c}{\textbf{Scale 100}}
& \multicolumn{4}{c}{\textbf{Scale 1,000}}
& \multicolumn{4}{c}{\textbf{Scale 10,000}} \\
\cline{2-5} \cline{6-9} \cline{10-13} \cline{14-17}

& R1 & R2 & R3 & Avg
& R1 & R2 & R3 & Avg
& R1 & R2 & R3 & Avg
& R1 & R2 & R3 & Avg \\
\hline

Sum (Create) [$\mu$s]
& 215 & 0 & 105 & 107
& 67 & 88 & 61 & 72
& 102 & 86 & 90 & 93
& 89 & 89 & 92 & 90 \\

Sum (Combine) [$\mu$s]
& 161 & 113 & 0 & 91
& 56 & 61 & 62 & 60
& 68 & 54 & 56 & 59
& 48 & 42 & 55 & 49 \\

Sum (FLP Verify) [$\mu$s]
& 0 & 0 & 0 & 0
& 0 & 5 & 0 & 2
& 2 & 2 & 2 & 2
& 1 & 2 & 2 & 2 \\

Sum (Aggr) [ms]
& 14.79 & 13.93 & 13.50 & 14.07
& 18.28 & 19.66 & 21.56 & 19.83
& 57.62 & 61.52 & 44.33 & 54.49
& 473.7 & 359.7 & 447.9 & 427.1 \\

\hline

Count (Create) [$\mu$s]
& 0 & 0 & 0 & 0
& 6 & 27 & 11 & 15
& 6 & 4 & 8 & 6
& 8 & 8 & 6 & 7 \\

Count (Combine) [$\mu$s]
& 0 & 57 & 54 & 37
& 67 & 71 & 38 & 58
& 55 & 60 & 64 & 60
& 65 & 65 & 58 & 63 \\

Count (FLP Verify) [$\mu$s]
& 0 & 0 & 0 & 0
& 0 & 0 & 0 & 0
& 3 & 2 & 2 & 2
& 3 & 3 & 3 & 3 \\

Count (Aggr) [ms]
& 21.31 & 17.28 & 14.25 & 17.61
& 19.78 & 21.03 & 16.65 & 19.15
& 48.33 & 61.59 & 58.90 & 56.27
& 516.3 & 347.7 & 340.9 & 401.6 \\

\hline
\end{tabular}%
}

\caption{Component-level VDAF performance across four
scales. Results are reported for three independent runs
(R1, R2 and R3), together with their average (Avg).
Create represents Leader PrepInit per input ($\mu$s);
Combine represents Leader combination and orchestration
per input ($\mu$s); FLP Verify represents the FLP
decision in PrepSharesToPrep ($\mu$s); and Aggr
represents the Collector fetch time per collection (ms).
Source: canonical three-run benchmark.}

\label{table:component_performance}

\end{table}

\end{landscape}

\end{document}